\documentclass{article}

\usepackage{sectsty,hyperref}
\allsectionsfont{\large \bf\sf}

\usepackage{amsmath,amssymb,amsfonts,amsthm,makeidx,graphicx,bbm}

\newcommand{\be}{\begin{equation}}
\newcommand{\ee}{\end{equation}}
\newcommand{\bea}{\begin{align}}
\newcommand{\eea}{\end{eqnarray}}
\newcommand{\id}{\mathbbm{1}}

\newcommand{\ket}[1]{|{#1}\rangle}
\newcommand{\bra}[1]{\langle{#1}|}

\title{Wigner's friend doesn't know quantum mechanics}

\author{Alessio Serafini}
\date{\small Department of Physics \& Astronomy, University College London\\Gower Street, London WC1E 6BT, United Kingdom}

\begin{document}

\maketitle

\abstract{Like others before me, I would argue that the `paradoxes' that may arise from extended Wigner's friend scenarios are proof that unwitnessed quantum measurements must result in an empirically relevant dephasing of the original quantum state (rather than pointing at any inconsistency in quantum theory itself). Although this has been essentially already remarked along similar lines of thought, I have deluded myself into believing that the present rendition of the argument is particularly clear, streamlined and possibly even of interest to some. The discussion around these friends of Wigner's also naturally calls for reiterating the effectiveness of a rigorous operational description of the theory, which is laid out here and discussed in some detail. I of course do not claim that the latter, like any other description or interpretation of unaltered, orthodox quantum theory, is free from the measurement problem, which ultimately looms over this whole debate (as well as neighbouring ones) like an implacable sword of Damocles.}

\section{\large {\sf \textbf{Unwitnessed measurements in quantum mechanics}}}

It is widely acknowledged that, since its establishment in mature form, quantum mechanics has admitted the existence of two distinct and ultimately irreconcilable classes of dynamical processes: continuous, deterministic evolutions governed by the Schrödinger equation -- or, equivalently by a master equation for open systems -- and discontinuous, stochastic jumps dictated by the Born rule and the associated von Neumann postulate.

However, there seems to be some disagreement within the broader community practicing and studying quantum mechanics, as to what happens if a quantum measurement occurs but is not recorded or, equivalently, if its record is forgotten: we shall refer to all of these situations as `unwitnessed' measurements, without implying any conscious agency by a hypothetical observer. This disagreement, peculiar as it is given the very fundamental nature of its object, is, in our opinion, worth looking into, as the clarifications that settle may be of relevance to part of the community.

Let us, to fix ideas, set the state of a quantum system to a superposition $\ket{\psi}=(\ket{0}+\ket{1})/\sqrt{2}$ and consider a projective measurement in the basis $\{\ket{0},\ket{1}\}$. According to one camp (which, allowing for some brutal simplification, we shall dub `unitary'), unwitnessed measurements do not involve any actual, specific quantum jump: all they will accomplish is to let the system interact, and thus entangle, with a probe, leading to the state $\ket{\varphi^{+}}=(\ket{00}+\ket{11})/\sqrt{2}$ (where the second digit refers to the probe system and $\ket{jk}=\ket{j}\otimes\ket{k}$). For future comparisons, let us re-express this state as a density matrix:
\begin{equation} \label{uni}
    \ket{\varphi^+}\bra{\varphi^+} = \frac12 \left(\ket{00}\bra{00}+\ket{11}\bra{11}+\ket{00}\bra{11}+\ket{11}\bra{00}\right).
\end{equation}
Typically, this assumption is made in the attempt to `dissolve' the measurement problem by denying quantum jumps an ontological status. Advocates of many-world, relational and modal interpretations tend to be drawn to this description.

The other camp which, for want of a better word, shall be called `stochastic', posits that, after the system-probe entangling interaction, an unwitnessed measurement does affect the global system by projecting it probabilistically onto the measurement basis: if the measurement outcome is not recorded, the global state will end up in the statistical mixture of outcomes determined through the von Neumann postulate, i.e., in the mixed state
\begin{equation}\label{stoca}
    \varrho = \frac12 \left(\ket{00}\bra{00}+\ket{11}\bra{11}\right).
\end{equation}
Of course, the states in Eqs.~(\ref{uni}) and (\ref{stoca}) lead to the same mixed local state $(\ket{0}\bra{0}+\ket{1}\bra{1})/2$ upon tracing out the probe, an aspect that has possibly lent credibility to the unitary description of measurements.

However, it should not come as a surprise that the two states of Eqs.~(\ref{uni}) and (\ref{stoca}) are not empirically equivalent. Adopting Eq.~(\ref{uni}) leads to blatant contradictions, such as the ragingly popular `extended Wigner's friend paradox'. We would submit that the production of strict consistency arguments to discriminate between the unitary and stochastic descriptions of quantum measurements is the main upshot of such a debate.

Because the off-diagonal terms entering Eq.~(\ref{uni}) generally involve macroscopic degrees of freedom, probing them directly through interference experiments would be in practice highly non-trivial (see Sec.~\ref{discu} for a brief discussion of how these two alternate views may impact the notion of macrorealism as well as of the unitarity of the evolution of isolated systems). Hence, the formulation of a gedanken experiment showing their contradictory status is in this case especially critical.

\section{\large \sf \textbf{Wigner's friend paradox}}

In the original formulation of the Wigner's friend argument, Wigner hypothesises a measuring friend inside an isolated lab and points out that, adopting the unitary view of quantum measurements, whilst the state of the system after the measurement is, for his friend, either $\ket{0}\bra{0}$ or $\ket{1}\bra{1}$, the state for Wigner himself will still be in the coherent superposition of Eq.~(\ref{uni}). Wigner limits himself to expressing a general unease with this state of affairs and uses this heuristic argument to suggest that the observer's consciousness may have something to do with enacting the collapse.\footnote{The authors are just reporting this narrative, whose cogency however largely escapes them. Note that Wigner will later disavow any active role of consciousness in quantum measurements.}

In 2018, Frauchiger and Renner reconsidered an extended version of Wigner's friend paradox in order to point out an actual logical contradiction within quantum theory \cite{renner}. Our take is that this scenario does not reveal an inherent inconsistency of quantum theory, but rather one in the unitary description of unwitnessed measurements. 

It is worthwhile here to revisit from scratch the extended Wigner's friend scenario, which involves two quantum systems and four `agents' -- two Wigners and their respective friends, as follows. 

The two pairs of Wigner and friend, denoted, respectively as $F$, $W$ and $\bar{F}$, $\bar{W}$, have each access to a quantum subsystem (a qubit, for simplicity). They first somehow prepare the pure state\footnote{Frauchiger and Renner describe this preparation as the toss of a (biased) coin following the preparation of the second subsystem in $\ket{0}$ or $\ket{+}$. Instead of resulting in a statistical mixture, this is then described as the production of the pure entangled state of Eq.~(\ref{psi}), in tie with the viewpoint that all evolution in an isolated system must be unitary. Measurements and preparations, being the two bridges between the classical and quantum worlds, have parallel conceptual statuses in the theory: the preparation of a pure quantum state would typically require a non-destructive measurement (an exception would be a deterministic cooling protocol). This prescription is equivalent to assume that the first subsystem is measured in step 1. Note that such details about the initial state preparation have no bearing on the argument that is being discussed here.} 
\begin{equation}\label{psi}
\ket{\psi} = \frac{1}{\sqrt3} \ket{00}+\sqrt{\frac23}\ket{1+}= \sqrt{\frac23} \ket{+0}+\frac{1}{\sqrt3}\ket{11} ,  
\end{equation}
where we adopt the notation $\ket{\mp}=(\ket{0}\mp\ket{1})/\sqrt{2}$ for each subsystem, and distribute it between the two pairs of friends. Then, the following measurements take place:
\begin{itemize}
\item[1.]$\bar{F}$ measures the first qubit in the $\{\ket{0},\ket{1}\}$ basis and does not broadcast the outcome.
\item[2.]${F}$ measures the second qubit in the $\{\ket{0},\ket{1}\}$ basis and does not broadcast the outcome.
\item[3.]$\bar{W}$ measures the first qubit in the $\{\ket{+},\ket{-}\}$ basis and broadcasts the outcome.
\item[4.]${W}$ measures the second qubit in the $\{\ket{+},\ket{-}\}$ basis.
\end{itemize}
The first two measurements are unwitnessed by the other agents. Now, if unwitnessed measurements are assumed to act unitarily, a contradiction arises concerning the probability of $W$ and $\bar{W}$ to both measure ``$-$''. 

In fact, if $\bar{W}$ measures and announces ``$-$'', all the agents, and in particular $W$, can infer from the second form of the state (\ref{psi}) that both $\bar{F}$ and ${F}$ must have measured ``$1$''.\footnote{The second measurement and the agent $F$ are not even required to build this argument, as it is sufficient for the agents to infer that $\bar{F}$ measured ``$1$'' to conclude that $W$ cannot measure ``$-$''. We have just decided to maintain the full original set-up for ease of comparison.} But then, from the first form of the state (\ref{psi}), they can also infer that $W$ must have measured ``$+$''. Hence, they conclude that ``$--$'' never occurs. These inferences are predicated on the assumption that unwitnessed measurements act on the measured subsystem by entangling it perfectly with a local probe (owned by each agent), which is immaterial when it comes to assessing the outcome of further measurements: all such measurements can be read out directly by applying the Born rule on the original state~(\ref{psi}). 

On the other hand, $W$ could also conclude, from the form of $\ket{\psi}$, that, when $\bar{W}$ measures ``$-$'', the global state must have collapsed into $\ket{-1}$, and that he will measure ``$-$'' with probability $1/2$. Since the probability that $\bar{W}$ measures ``$+$'' is $1/6$, the outcome ``$--$'' will occur with probability $1/12$, and not zero.

This contradictory scenario exploits quantum interference, and thus hinges on the preservation of off-diagonal, coherent terms upon unwitnessed measurements. As we are about to see, the stochastic description of quantum measurements solves the paradox, showing that the only consistent, tenable view is that something really happens on a quantum system, {\em beyond the mere unitary dynamics entangling it with a probe}, when an unwitnessed measurement occurs! Note that this resolution has essentially already been put forward in \cite{sudbury}; among the plethora of reactions to the original extended Wigner's friend argument, the reframing in terms of local friendliness conditions is also worth mentioning \cite{bong}.

\section{\large \sf \textbf{Resolution of the paradox}}

Let us then just apply the update criterion illustrated in Eq.~(\ref{stoca}) to the four steps outline above. The evolution of the quantum state for agent $W$ (see the next section for a thorough discussion of what this actually means\ldots) unfolds as follows (in point 3, we assume the outcome ``$-$'', which is the object of contention)
\begin{itemize}
\item[1.] $\ket{\psi}\bra{\psi} \mapsto \varrho_1 = \frac13 \ket{00}\bra{00}+\frac23\ket{1+}\bra{1+}$.
\item[2.] $\varrho_1 \mapsto \varrho_2 = \frac13 \ket{00}\bra{00}+\frac13\ket{10}\bra{10} + \frac13\ket{11}\bra{11}$.
\item[3.] $\varrho_2 \mapsto \varrho_3 = \frac23 \ket{-0}\bra{-0}+\frac13\ket{-1}\bra{-1}$ (conditional on outcome ``$-$'', occurring with probability $1/2$).
\item[4.] The conditional probability of finding ``$-$'' is $1/2$. The overall probability of ``$--$'' is $1/4$. 
\end{itemize}
No contradiction can arise here: as apparent from the inspection of point 2 above, upon measuring ``$-$'' on $\varrho_2$, $\bar{W}$ cannot retrodict $\bar{F}$'s outcome, and hence also cannot predict $\bar{W}$'s outcome. Interestingly, not only are the inferences about preceding outcomes that emerge in the paradox uncalled for (i.e., plain wrong), but even the probabilities, modulated by quantum interference, are completely off. This is because unwitnessed quantum measurements act as total dephasing channels in the measurement basis, washing out all interference.

Notice that if the second measurement, by $F$, did not occur, the probabilities would instead be $1/2$ and $1/6$: the disturbance of such an unwitnessed measurement is in principle empirically testable.

Although these simple calculations dispel the paradox, this setting calls for a detailed clarification concerning the meaning of the (different) quantum states associated to each agent. Whilst maintaining a dispassionate approach towards the thorny matter of what a quantum state represents, maintaining an open mind to the vast plethora of legitimate -- yet ultimately unsatisfactory -- interpretations, we shall first take an operational stance, just because it is very expedient to clarify the matter at hand.

\section{\large \sf \textbf{Quantum states and quantum measurements -- heeded or forgotten -- from a strict operational viewpoint}}\label{discu}

Wigner's friend scenarios, with their emphasis on agents, lend themselves naturally to subjectivist interpretations of the quantum state, where the latter is but a state of knowledge of a certain agent about a quantum system, and thus different agents may have different states for the same system. The most accomplished of such framework is certainly qubism, a pun for `quantum Bayesianism', where the subjective nature of the quantum state ties in with the subjectivist, Bayesian, interpretation of probabilities, as degrees of belief of rational agents according to a well defined decision theory. This approach is absolutely legitimate and compatible with the stochastic description of measurements, and thus with the resolution of the paradox we presented.\footnote{Somewhat against the current cultural trend, the authors are wary of dismissing the frequentist, objectivist interpretation of probabilities. Albeit fraught with problems (such as, quite simply, the inability to provide bounds on the convergence of finite-size ratios to the actual probability), one should bear in mind that the subjectivist viewpoint is also somewhat problematic, and it thus seems unwise to disregard an approach, such as the objectivist one, that has a clear appeal in terms of intuitive directness. This is just a footnote since the interpretation of probabilities, while more relevant to quantum mechanics than often assumed (because fundamental probabilities, unrelated to ignorance, emerge from the Born rule!), is not quite central to our discussion: the operational construction that follows could use either subjective or objective probabilities.}

However, here, we would like to showcase how quantum states can also be interpreted objectively and yet vary from agent to agent, which is a typically overlooked possibility. We will achieve this through a strict operational definition of a quantum state:
\begin{quote}
A quantum state is an equivalence class of recipes for the preparation of an infinite ensemble of identical quantum systems.
\end{quote}
Notice that this has to be taken literally: we really mean that each $\varrho$ can be bijectively mapped into a (possibly infinite) set of lists of instructions, telling an agent exactly what to do in order to create the quantum state $\varrho$. For instance, the maximally mixed state $\varrho=\id_d/d$, where $\id_d$ is the identity operator in dimension $d$, corresponds to the recipe `take a quantum system of dimension $d$', without any further instruction. Let us emphasise that this definition is an objective property of an infinite ensemble of systems -- which can then be put to test in compliance with the probabilistic nature of the Born rule -- and is not related to the `knowledge' in possession of the relevant agent. Of course, consistency requires each involved agent to be accurately aware of the whole set of operations affecting the quantum system, albeit information concerning actualised measurement outcomes may differ among the different agents. 

Indeed, the state of each preparing agent may still differ in this definition if measurements and {\em filtering}, i.e., the conditional preparation of states based on certain measurement outcomes, take place. For instance, say both $F$ and $W$ share the same qubit system, initially prepared in the state $\ket{+}$. If $F$ performs a measurement in the $\{\ket{0},\ket{1}\}$ basis, and decides to filter and only keep the state if the outcome is ``$0$'' without broadcasting the outcome to $W$, she will have prepared the state $\ket{0}$, {\em at the cost of discarding half her sample}. $W$, aware that a measurement is occurring but not of the specific outcome, keeps the whole sample, and ends up with the maximally mixed state $\id_2/2$. He could possibly decide to change his recipe and discard blindly half the time, but that would amount to preparing the same state with only half the sample! The same physical system can thus belong to the different infinite ensembles, and thus to different quantum states, one filtered to be always in the $\ket{0}$ state, the other in $\ket{0}$ or $\ket{1}$ 50\% of the time. This operational description of measuring and filtering is compatible with what we dubbed the stochastic description of measurements, and thus is not subject to any Wigner's friend paradox.

\subsection{\large \sf \textbf{Excursus: Locality of measurements in the operational description}}

Although not directly relevant to the Wigner's friend discussion, it seems appropriate to highlight how the operational definition of a quantum state given above is completely `local' with regard to reductions due to measurements, in the following sense. 

Say $A$ and $B$ share the entangled quantum state $\ket{\varphi^{+}}=(\ket{00}+\ket{11})/\sqrt2$, each of them owning a qubit. For agent $B$, the initial state of his qubit is therefore the maximally mixed one $\id_2/2$, corresponding to the specific recipe:
\begin{itemize}
\item[i)] Prepare the global state $\ket{\varphi^+}$.
\item[ii)] Keep your qubit.
\end{itemize}
Assume now that $A$ measures her qubit in the $\{\ket{0},\ket{1}\}$ basis. Her qubit does collapse to $\ket{0}$ or $\ket{1}$ according to the outcome. This is because her state preparation accordingly changes depending on the outcome, becoming (assuming the outcome is zero):
\begin{itemize}
\item[i)] Prepare the global state $\ket{\varphi^+}$.
\item[ii)] Keep your qubit.
\item[iii)] Measure in $\{\ket{0},\ket{1}\}$ basis {\em and keep only if outcome is} $0$.
\end{itemize}
This is what in control theory is called a {\em conditional} state: another conditional preparation occurs in parallel, of the state $\ket{1}$, in this case with probability $1/2$. The overall infinite ensemble splits into two infinite ensembles, and agent $A$ possesses the information to tell which individual system belongs to which ensemble. 

But, unless told, agent $B$ does not possess this information as soon as $A$ measures. Thus, nothing at all happens to his qubit's state, which will only collapse according to the measurement outcome when $A$ sends her classical information about the outcome to $B$. Then, and only then, does $B$'s state changes, according to the conditional recipe (for $\ket{0})$:
\begin{itemize}
\item[i)] Prepare the global state $\ket{\varphi^+}$.
\item[ii)] Keep your qubit.
\item[iii)] $A$ measures in $\{\ket{0},\ket{1}\}$ basis and tells you the outcome: you keep the qubit only if outcome is $0$.
\end{itemize}
And likewise for $\ket{1}$.
Note that `keeping' a system is an {\em active} operation on the ensemble, which should completely soothe the `spooky action at a distance' unease. Nothing is spooky here, because nothing acts at a distance! This description of measurements and collapses is entirely local, in the relativistic sense that no action outside a causal light cone can ever affect a quantum state.\footnote{This dynamical notion of locality, as stated, should not be confused with quantum non-locality, as in the existence of correlations allowing for the violation of Bell inequalities. This overlapping nomenclature is unfortunate but probably all too ingrained to be challenged: quantum mechanics is dynamically completely local but allows for quantum non-locality at the same time!} 
After a fashion, the `no collapse without signalling' prescription we just highlighted is complementary to the standard `no signalling despite quantum correlations', which is a standard trope of quantum information. One needs to exchange classical information to enact the local collapse of an entangled state and, conversely, one cannot send classical information through quantum entanglement (albeit the correlations are very much there!).

A couple of further comments are worthwhile here. First, one may notice that this example did not require any change of basis: in this respect, our description would apply to classical coins and probability distributions too. Furthermore, note that this consistent operational rendition makes all efforts struggling to reconcile quantum conditional dynamics and Lorentz-covariant quantum field theories completely unnecessary. Notice also that, in less detail and without necessarily relying on a strict operational definition of quantum states, the absence of collapse without messaging has been emphasised before \cite{peres}.

\section{\large \sf \textbf{Quantum measurements and the evolution of isolated systems}}

The stochastic description of measurements is free from paradoxes and perfectly adherent to the empirical practice, as it can be described operationally. Yet, it does come at a lofty cost, especially for a certain brand of theoretical physicist. In fact, it implies that the evolution of a perfectly isolated quantum system upon unwitnessed measurements is not unitary. Notice that, by a strict reading of the projection postulate and of the Born rule, this fact is not an illusion due to the entanglement of one probe with the next down the von Neumann chain: quantum measurements, we have seen, {\em do occur}, and they must result in stochastic jumps, which in turn must lead to entropy if the measurement record is unknown. {\em The product of a measurement act is really the establishment of classical correlations between classical records and quantum systems}.\footnote{Classical systems, such as measurement records can be fully embedded into quantum mechanics as systems whose states are always diagonal in a given basis.} Agents aware of the measurement outcome would be able to tidy the system up by assigning it to a certain outcome through the filtering processes explained above, thus lowering the entropy of its ensemble, whilst agents that do not know will have to live with the classical ignorance and thus with the entropy that was produced.

This creation of entropy, reminiscent of the entropy production processes often assumed as primitive in the study of complex systems \cite{dorfman}, is absolutely contradictory in terms of the deterministic microscopic dynamics governed by the Schrödinger equation, which is precisely the essence of the measurement problem. This puts the attempts to justify the unitary description of measurements in a different light: their main objective is indeed to escape this entropic incongruence. As we have shown, however, the analysis of Wigner's friend scenarios leaves no leeway for such escapes. 

\section{\large \sf \textbf{Quantum interpretations}}

A few words are in order concerning the status of alternative interpretations of quantum mechanics in the face of potential Wigner's friend paradoxes.

The obsessive compulsive reader may have noticed that we steered clear of employing the word `interpretation' for our operational definition of the quantum state. The latter is in fact just functional to a `description' of the experimental practice, which implies no transcendent ontology and thus can provide no `interpretation' of ontological elements (such as the `quantum state', which is invested with ontological status in most quantum interpretations). 

Our operational description of the quantum state is certainly not new: it was already introduced, in the very same terms, by Ballentine, as the cornerstone of his `statistical' interpretation of quantum theory \cite{ballentine}. Ballentine, however, pairs this definition with an actual `interpretation', by claiming that, {\em fundamentally}, quantum mechanics (more specifically, the Born rule) does not describe a single system but rather infinite ensembles of equally prepared systems. Thus, argues Ballentine, there is no need to justify the emergence of probabilities: the probabilistic behaviour of infinite ensembles of microscopic systems undergoing measurements is what the wave-function, evolving deterministically under the Schrödinger equation, is meant to represent. Let us just briefly point out that, like most others, this interpretation also ultimately fails to justify why certain systems (pairs of macroscopic probes and microscopic apparata) need to be described in bunches of infinite ensembles whilst others (unobserved microscopic systems) can be described by deterministic, continuous evolutions.\footnote{A full discussion of the measurement problem is certainly beyond the scope of this short essay, but let us still just point out that collapse models, which are indeed alternate theories rather than mere interpretations, are the only option that offers a meaningful discrimination between the two types of dynamics. The fundamental noise they invoke was however never observed.} What makes a system made of atoms `observed'? This is the ultimate mystery of the measurement problem, which has so far escaped a fully satisfactory unraveling.

At variance with Ballentine's interpretation, our operational definition only requires that the recipe describes the {\em preparation} of an infinite ensemble (which is key in filtering scenarios), but then applies, probabilistically, also to single instances of systems. This subtle, salient difference allows us to claim that our definition forms the core of what is known as the `Copenhagen interpretation'.\footnote{It is notoriously difficult to pin down what the Copenhagen interpretation is: given his profundity and intelligence, Bohr was in fact typically contradictory and confusing as to this matter, as is appropriate, given that the matter is still contradictory and confusing to this day. Rather than poking fun at Bohr for his apparent ramblings, we invite the reader to consider the amount of `solutions' to the measurement problem put forward over the last 100 years, as well as their often disconcerting naïveté.} Without claiming any philological scholarship (and actually actively despising it), we would venture the assertion that the Copenhagen interpretation may be regarded as the operational description given above complemented with the philosophical stance that a pure quantum state constitutes the most complete description of a system ever achievable.

Of course, all such operational `interpretations', fully embracing the stochastic description of measurements, are safe from the threat posed by Wigner's friendships. Moreover, in stark disagreement with the articulate discussion contained in the original paper, where interpretations are tensioned against the `paradox' in terms of three specific propositions, we would also claim that {\em all} interpretations of quantum mechanics, if they really are to be interpretations of the same theory, based on the same body of empirical evidence, must be compatible with the stochastic description of unwitnessed measurements and thus with any Wigner's friend scenario.\footnote{At the risk of repetition, let us recall once more that collapse models are not interpretations as such, but alternative theories, where fundamental dynamics are not unitary by design. Of course, in any case, they also fare well in the face of Wigner's friend paradoxes.} Even many-world depictions, with their emphasis on unitarity, have to confront the Born rule and the entropy stemming from unwitnessed measurements. Relational quantum mechanics \cite{rovelli}, on the other hand, may reject stochasticity of unwitnessed events, and possibly lend a flank to the type of logical contradiction, although the authors are not privy to what a fully relational formulation of quantum theory might actually look like.

Typically, these discussions are subtle and require many a word. However, in this case we feel there is not much to be said, other perhaps than clarifying that proposition $Q$ from the original paradox paper \cite{renner}, which is supposed to uphold the application of the formalism of quantum mechanics at all scales, including at the observer's level, in the original paradox paper, is simply not quantum mechanics. Quantum mechanics never fundamentally states that global, system-observer supersystems should always remain in pure states. This is where the essence of the measurement problem lies, whence the partial misunderstanding in the ensuing debate. 

\section{\large \sf \textbf{Coda: forgetfulness and the physical world}}

Forgetfulness (our poetic double for `unawareness’) of past events — such as measurement outcomes — has, beyond all doubt, to do with `information’.
As such, one may naively expect it to be merely a missing piece in our representation of some external `physical reality’. And yet, as our edifying tales involving Wigner and his friends illustrate very clearly, forgetfulness holds the power to affect the states of physical systems themselves. It does so to such an extent and in such a significant way that descriptions that distort or disregard such a power (like the unitary description of quantum measurements) fall pray to paradoxes and are ultimately not even tenable.

We have also seen that the ability of forgetfulness to affect a physical system is emphasised by the adoption of an operational framework, in that the operations that define quantum states in the latter are naturally dependent on the knowledge held by hypothetical agents. 
In this regard, we would dare to suggest that operationalism has, in some sense, always provided the philosopher with a shortcut allowing for direct contact and interplay between representation and empirical world, at the hefty cost of stifling richer ontological narratives \cite{serafozzi}.

\subsection*{\sf \textbf{Acknowledgments}}
The author would like to thank Emanuele Panella, Lorenzo Braccini and Jack Clarke for several interesting exchanges on this and other 
(more or less related) matters.


\end{document}